\documentclass[11pt]{amsart}

\usepackage{amsmath}
\usepackage{amssymb}
\usepackage[margin=1in]{geometry}
\usepackage{hyperref}
\usepackage[foot]{amsaddr}

\newtheorem{theorem}{Theorem}[section]
\newtheorem{lemma}[theorem]{Lemma}
\newtheorem{proposition}[theorem]{Proposition}
\newtheorem{corollary}[theorem]{Corollary}
\newtheorem{definition}[theorem]{Definition}
\newtheorem{claim}[theorem]{Claim}
\theoremstyle{remark}

\newcommand{\R}{\mathbb{R}}
\newcommand{\N}{\mathbb{N}}
\newcommand{\Tr}{\mathsf{Tr}}
\newcommand{\diag}{\operatorname{diag}}
\newcommand{\sgnmat}{\operatorname{sign}}

\newcommand{\Mcount}[1][n]{M_{\mathsf{count}}^{(#1)}}
\newcommand{\Hcount}[1][n]{H_{\mathsf{count}}^{(#1)}}

\begin{document}

\title[On the Hadamard Norm of Prefix-sum Matrix]
{On the Hadamard Norm of Prefix-sum Matrix}
\author{Jalaj Upadhyay}
\address{Rutgers University, USA}
\email{jalaj.upadhyay@rutgers.edu}
 
%\date{\today}

\begin{center}
    \textit{To Monika Henzinger on the occasion of her 60th birthday}
\end{center}
\begin{abstract}
    In this paper, we study lower bounds on lower-triangular all-ones matrices that appear naturally in differential privacy continual counting and its application in private training. For $n\geq 2$, let $\Hcount[n] \in\R^{n\times n}$ be the symmetric Hankel  matrix defined by  $\Hcount[n] [i,j]=\mathbf{1}_{\{i+j>n\}}$. We show  that, for all sufficiently small $\epsilon>0$, there is an infinite family of trace one positive definite diagonal matrices $P_g(\epsilon)$ such that 
    \begin{align*}
        \left\|P_g(\epsilon)^{1/2}\Hcount[n] P_g(\epsilon)^{1/2}\right\|_{S_1}   >\frac{1}{n}\|\Hcount[n] \|_{S_1},
    \end{align*}
    where $\| \cdot \|_{S_1}$ denotes the Schatten-$1$ norm. 
  
    Since the Hadamard norm is invariant under permutation, as a direct corollary of this result, we get an improvement over the best known lower bound on the Hadamard norm of the prefix-sum matrix by Mato\v{u}sek, Nikolov and Talwar (IMRN, 2020) and wider class of witness matrices than proposed in recent work of Henzinger, Kalinin, Upadhyay, and Upadhyay (arXiv 2612.44794).
\end{abstract}

\maketitle

\section{Introduction}
\label{sec:introduction}
Differential privacy~\cite{dwork2006calibrating} is a guarantee of a randomized algorithm that ensures that the presence or absence of a data point does not change the output much. Since its inception, it has found applications in many agencies, both for-profit~\cite {apple,mcmahan2022federated} and non-profit~\cite {abowd20222020}, and several statistical and learning-theory tasks can now be performed efficiently and with high accuracy while ensuring differential privacy. Among these tasks, one of the most practical problems in the age of machine learning is differentially private training.

Given its importance in real-world applications, there has been considerable development of differentially private learning algorithms that can be deployed at scale. Recently, a series of works leveraged private (online) learning using differentially private follow-the-regularized leader (DP-FTRL), which uses a differentially private (weighted) prefix-sum query as a central subroutine~\cite{kairouz2021practical, pillutla2025correlated}. 

A (weighted) prefix-sum problem can be cast as a matrix-vector product problem, where the matrix is a lower-triangular matrix. For the simplest case of prefix-sum, it can be shown that the resulting error (using {\em matrix factorization mechanism}~\cite{li2015matrix, nikolov2014new, nikolov2013geometry}) depends on certain matrix norms (called the $\gamma_2$ norm) of the {\em counting matrix} $\Mcount[n]$ (i.e., a lower-triangular all-one matrix). In the recent past, several works have used matrix mechanisms to get tighter accuracy bounds on answering counting queries under the continual observation model~\cite{dvijotham2024efficient,henzinger2022constant,henzinger2025normalized, henzinger2025improved,henzinger2024unifying, pillutla2025correlated}.

In this paper, we are mainly interested in proving a lower bound on $\gamma_2(\Mcount[n])$, which naturally leads us to study the {\em dual form} of $\gamma_2(\cdot)$ norm~\cite{haagerup1980decomposition, haagerup1993bounded}. Let $\mathcal D$ be the set of trace one diagonal positive semidefinite matrices. For a matrix $C$, the dual formulation of $\gamma_2(\cdot)$ is 
$$\gamma_2(C) = \max \left\{ \left\|P^{1/2}CQ^{1/2}\right\|_{S_1}: P, Q \in \mathcal D \right\},$$ 
where $\| \cdot \|_{S_1}$ denotes the Schatten-$1$ norm.

When $C=\Mcount[n]$, the current best known lower bound by Mato\v{u}sek et al.~\cite{matouvsek2020factorization} picks $P=Q=I/n$ to get 
\[
\gamma_2(\Mcount[n]) \geq {1 \over n}\| \Mcount[n]\|_{S_1}.
\]

The exact value of this lower bound has been subsequently computed~\cite{dvijotham2024efficient, henzinger2025normalized}.  In this paper, we give an infinite family of matrices in $\mathcal D$ that improves the existing lower bound. Since $\gamma_2$-norm is invariant under permutation of rows and columns~\cite{matouvsek2020factorization}, we will consider a symmetrization of the prefix-sum matrix. 

\subsection{Main Theorem}
Fix an integer $n\geq 2$ and let $\mathbb R$ denote the set of real numbers. Unless stated otherwise, throughout the paper, indices range over $\{1,\ldots,n\}$. Define the real symmetric Hankel matrix $\Hcount[n] \in\R^{n\times n}$ by its $(i,j)$-th entry 
\begin{align*}
    \Hcount[n] [i,j]  =  \mathbf{1}_{\{i+j>n\}} := 
    \begin{cases}
        1 & i+j > n \\
        0 & \text{otherwise}
    \end{cases} ,  \qquad 1\leq i,j\leq n,
\end{align*}

Let $E_n$ denote the exchange matrix, $E_n[i,j] := \mathbf{1}_{\{i+j=n+1\}}$ and $\Mcount[n]$ be the lower-triangular all-ones matrix, $\Mcount[n][i,j]:=\mathbf{1}_{\{j\leq i\}}$. It is easy to verify that  $\Hcount[n] =\Mcount[n]E_n,$ and $\Hcount[n] $ is a Hankel matrix. Since $E_n$ is a permutation, any lower bound on $\Hcount[n] $ implies a lower bound on $\Mcount[n]$ by picking $Q=E_nP$. 

For an $n \times n$ real symmetric matrix $X$, let $X=Q\Lambda Q^{\top}$ be its eigenvalue decomposition, i.e., $Q \in \R^{n \times n}$ is an orthogonal matrix formed by eigenvectors of $X \in \R^{n \times n}$ and $\Lambda$ is a diagonal matrix whose entries are eigenvalues of $X$. We use the notation of Mathias~\cite{mathias1993hadamard} and define 
\begin{align*}
    |X| &:=Q|\Lambda|Q^{\top},  \quad \text{and} \quad   \|X\|_{S_1} :=\Tr(|X|)    =\sum_{j=1}^n |\lambda_j(X)|
\end{align*}
to be the absolute value and the Schatten-$1$ norm of a self-adjoint matrix $X$, respectively.

\begin{definition}
    Let $\R_{++}$ denote the set of positive real numbers and $g:\N\to\R_{++}$. Define
    \begin{align*}
        G_n:=\sum_{j=1}^n g(j) \quad \text{and} \quad P_g   :=\diag\!\left(\frac{g(1)}{G_n},\ldots,\frac{g(n)}{G_n}   \right) \in \mathcal D.
    \end{align*}

    For $\epsilon\in[0,1]$, define $P_g(\epsilon):=(1-\epsilon)\frac{I_n}{n} + \epsilon P_g \in \mathcal D$, where $I_n$ is the $n \times n$ identity matrix. 
\end{definition}

It is easy to see that $P_g(\epsilon) \in \mathcal D$ for all $\epsilon \in [0,1]$. 
For brevity, let us fix the following notations:  
\begin{align}
    B_g(\epsilon)  &:=P_g(\epsilon)^{1/2}\Hcount[n] P_g(\epsilon)^{1/2} \quad \text{and} \quad   f_g(\epsilon)   :=\|B_g(\epsilon)\|_{S_1}.
    \label{eq:def-fg}
\end{align}

With these notations and definition in hand, we are ready to present our main result. 
\begin{theorem}[Main theorem]
    \label{thm:main}
    Let $n\geq2$ be a natural number. Let $g:\N\to\R_{++}$ be a monotonically non-decreasing non-constant function on $\{1, \cdots, n\}$. Then for every such function $g$, there   exists $\epsilon_{n,g}\in(0,1)$ such that, for every   $\epsilon\in(0,\epsilon_{n,g}]$, $f_g(\epsilon) >f_g(0).$
\end{theorem}
Note that the conclusion of Theorem~\ref{thm:main} is equivalent to 
\begin{align*}
    \left\|P_g(\epsilon)^{1/2}\Hcount[n] P_g(\epsilon)^{1/2}\right\|_{S_1}    >\frac{1}{n}\|\Hcount[n] \|_{S_1}, \quad \text{where} \quad P_g(\epsilon) \in \mathcal D.
\end{align*}

It is well known that, for any positive semidefinite matrix $M$, $\gamma_2(M)=\| M\|_{\operatorname{op}}$ and for any {\em generalized circulant matrix} $C$, $\gamma_2(C) = \frac{1}{n}\|C\|_{S_1}$~\cite{mathias1993hadamard} (see Mathias~\cite{mathias1993hadamard} for the definition of generalized circulant matrix and the proof of these claims). Combined with Lemma~\ref{lem:spectral-Mn}, this result shows that the prefix-sum matrix lies somewhere in between. In a recent work, Henzinger et al.~\cite{henzinger2026tightbounddifferentiallyprivate} gave an explicit matrix $P$ that strictly improves the lower bound of Mato\v{u}sek et al.~\cite{matouvsek2020factorization}. Our result can be seen as a generalization of their work.

Our proof relies on two results. 
\begin{enumerate}
	\item We first show in Theorem~\ref{thm:diagonal-monotonicity} that the diagonal entries  of the absolute value of a self-adjoint  matrix,  $|\Hcount[n] |=((\Hcount[n])^2)^{1/2}$, are strictly monotonic.
	\item We then compute the first variation $f_g'(0)$ and express it as a positive multiple of the empirical covariance between $g(i)$ and $i$-th diagonal entry of  $|\Hcount[n] |$. 
\end{enumerate}

\section{Preliminaries and Auxiliary Results}
\label{sec:basic-results}
In this section, we recall some basic results and prove some identities that are used in our proof. We first state the following identity, which we believe is a well known identity, but we present a proof for the sake of completion. 

\begin{lemma}
    \label{lem:covariance-identity}
    For arbitrary real sequences $(a_i)_{i=1}^n$ and $(b_i)_{i=1}^n$,
    \begin{align}
        \sum_{i=1}^n a_ib_i -\frac{1}{n} \left(\sum_{i=1}^n a_i\right) \left(\sum_{i=1}^n b_i\right) =\frac{1}{n} \sum_{1\leq i<j\leq n} (a_j-a_i)(b_j-b_i).
        \label{eq:covariance-identity}
    \end{align}
    In particular, if both sequences are nondecreasing and neither is constant, and if one of them is strictly increasing, then the quantity in equation \eqref{eq:covariance-identity} is strictly positive.
\end{lemma}

\begin{proof}
    We can write 
    \begin{align*}
        \sum_{i,j=1}^n(a_j-a_i)(b_j-b_i) &=2n\sum_{i=1}^n a_ib_i -2\left(\sum_{i=1}^n a_i\right) \left(\sum_{i=1}^n b_i\right).
    \end{align*}
  
    The summand is $0$ when $i=j$, and the terms indexed by $(i,j)$ and $(j,i)$ are equal. Therefore 
    \begin{align*}
        2n\sum_{i=1}^n a_ib_i -2\left(\sum_{i=1}^n a_i\right) \left(\sum_{i=1}^n b_i\right) = 2\sum_{1\leq i<j\leq n}(a_j-a_i)(b_j-b_i).
    \end{align*}
  
    This gives us equation \eqref{eq:covariance-identity}. Now if the seuqence are non-constant non-decreasing and one of them is strictly increasing, then all summands on the RHS of equation \eqref{eq:covariance-identity} are nonnegative. This is because,   any non-constant and non-decreasing sequence has at least one pair $i<j$ with a strict increase, and the other sequence is strictly increasing, at  least one product is strictly positive. Therefore the entire sum is strictly positive.
\end{proof}

We next prove the strict monotonicity of diagonal entries of $|\Hcount[n] |$. Since $|A| = (A^2)^{1/2}$, we identify the structural properties of  $(\Hcount[n]) ^2$ and use its eigenvalue decomposition to compute the diagonal entries of $|A|$.

\begin{proposition}
    \label{prop:An-square}
    Define $M_n\in\mathbb Z^{n\times n}$ by $M_n[i,j]:=\min\{i,j\}.$ Then $(\Hcount[n])^2=M_n.$
\end{proposition}

\begin{proof}
    Fix $1\leq i,j\leq n$. By the definition of $\Hcount[n] $, 
    \begin{align*}
        (\Hcount[n])^2[i,j]   &=\sum_{k=1}^n \mathbf{1}_{\{i+k>n\}} \mathbf{1}_{\{k+j>n\}} =\#\bigl\{k\in\{1,\ldots,n\}:~k>n-i\text{ and }k>n-j\bigr\} \notag\\
        &=\#\bigl\{k\in\{1,\ldots,n\}: k>n-\min\{i,j\} \bigr\} =\min\{i,j\} =M_n[i,j].
    \end{align*}
    
    Since this holds for every $i,j$, we have Proposition~\ref{prop:An-square}.
\end{proof}

It is easy to verify that $M_n=\Mcount[n](\Mcount[n])^{\top} \succ 0.$ Since the matrix $\Mcount[n]$ is a lower triangular all-one invertible matrix, we have the following corollary.

\begin{corollary}
    \label{cor:absolute-value}
    The matrix $\Hcount[n] $ is invertible and $|\Hcount[n] |=M_n^{1/2},$  where $M_n^{1/2}$ is the unique positive-definite square root of $M_n$.
\end{corollary}

Let $N=2n+1$ and $\theta_k:=\frac{(2k+1)\pi}{N}$ for $0\leq k\leq n-1$. The following can be easily verified.

\begin{lemma}[Eigenvalue decomposition of $M_n$]
    \label{lem:spectral-Mn}
    For $0\leq k\leq n-1$, define $v_k\in\R^n$ and $\mu_k \in \R$ by
    \begin{align*}
        v_k[j] :=\frac{2}{\sqrt{N}}\sin(j\theta_k) \quad \text{and} \quad \mu_k :=\frac{1}{4\sin^2(\theta_k/2)}.
    \end{align*}
    Then $(v_0, \cdots, v_{n-1})$ is an orthonormal basis of $\R^n$, and $M_nv_k = \mu_k v_k$. That is $\{(v_k,\mu_k)\}_{k=0}^{n-1}$ are the eigenvector-eigenvalue pair of $M_n$. 
\end{lemma}

\begin{corollary}
\label{cor:diagonal-formula}
    For every $1\leq i\leq n$,
    \begin{align}
        |\Hcount[n] |[i,i] =M_n^{1/2}[i,i] =\frac{2}{N} \sum_{k=0}^{n-1} \frac{\sin^2(i\theta_k)}{\sin(\theta_k/2)}.
        \label{eq:diagonal-formula}
    \end{align}
\end{corollary}

\begin{proof}
    By Corollary~\ref{cor:absolute-value} and Lemma~\ref{lem:spectral-Mn},
    \begin{align*}
        M_n^{1/2}[i,i] &=\sum_{k=0}^{n-1}\sqrt{\mu_k} v_k[i]^2 =\sum_{k=0}^{n-1} \frac{1}{2\sin(\theta_k/2)} \frac{4}{N}\sin^2(i\theta_k) =\frac{2}{N} \sum_{k=0}^{n-1} \frac{\sin^2(i\theta_k)}{\sin(\theta_k/2)}.
    \end{align*}
    Here $0<\theta_k<\pi$, so $\sin(\theta_k/2)>0$.
\end{proof}

As mentioned in Section~\ref{sec:introduction}, at the first step, we prove that the diagonal entries of $|A|$ are strictly monotonic. To prove it, we collect some basic results. For brevity, define
\begin{align}
    m_{n,i}:=M_n^{1/2}[i,i] \qquad \text{for all}  \qquad 1\leq i\leq n. \label{eq:def-mni}
\end{align}

\begin{proposition}
    \label{prop:adjacent-gap}
    For every $1\leq i\leq n-1$,
    \begin{align}
        m_{n,i+1}-m_{n,i} =\frac{2}{N} \left(\frac{\sin^2\!\left(\frac{n(4i+3)\pi}{2N}\right)}{\sin\!\left(\frac{(4i+3)\pi}{2N}\right)} + \frac{\sin^2\!\left(\frac{n(4i+1)\pi}{2N}\right)}{\sin\!\left(\frac{(4i+1)\pi}{2N}\right)} \right).
        \label{eq:adjacent-gap}
    \end{align}
\end{proposition}

\begin{proof}
    Using the identity $\sin^2((i+1)\theta)-\sin^2(i\theta) =\sin(\theta) \sin((2i+1)\theta)$, Corollary~\ref{cor:diagonal-formula} gives us  
    \begin{align*}
        m_{n,i+1}-m_{n,i} &=\frac{2}{N} \sum_{k=0}^{n-1} \frac{\sin(\theta_k)\sin((2i+1)\theta_k)}{\sin(\theta_k/2)} = \frac{4}{N} \sum_{k=0}^{n-1}\cos(\theta_k/2)\sin((2i+1)\theta_k).
    \end{align*}
  
    Using $2\sin(a)\cos(b)=\sin(a+b)+\sin(a-b),$ with $a=(2i+1)\theta_k$ and $b=\theta_k/2$,  we obtain
    \begin{align}
        m_{n,i+1}-m_{n,i} &=\frac{2}{N} \sum_{k=0}^{n-1}\left[\sin\!\left((2k+1)\frac{(4i+3)\pi}{2N}\right) + \sin\!\left((2k+1)\frac{(4i+1)\pi}{2N} \right) \right].
        \label{eq:gap-odd-sine-sums}
    \end{align}

    For every $x\notin\pi\mathbb{Z}$, the geometric-series identity gives
        \begin{align*}
            \sum_{k=0}^{n-1}e^{\mathrm{i}(2k+1)x} &=e^{\mathrm{i}x} \frac{1-e^{2\mathrm{i}nx}}{1-e^{2\mathrm{i}x}}.
   \end{align*}
  
   Taking imaginary parts and simplifying gives
   \begin{align}
        \sum_{k=0}^{n-1}\sin((2k+1)x)=\frac{\sin^2(nx)}{\sin x}. 
        \label{eq:odd-sine-sum}
    \end{align}
  
    For $1\leq i\leq n-1$, both angles $(4i+1)\pi/(2N)$ and $(4i+3)\pi/(2N)$ lie strictly between $0$ and $\pi$, so we can use equation~\eqref{eq:odd-sine-sum}. Substituting it into equation \eqref{eq:gap-odd-sine-sums} completes the proof of Proposition~\ref{prop:adjacent-gap}.
\end{proof}

The following claim is a straightforward use of trigonometric identities and is left as an easy exercise. 
\begin{claim}
    \label{claim:vanishing-numerator}
    For odd $0<m<2N$, $\sin\left(\frac{nm\pi}{2N}\right)=0$  if and only if $n$ is even and $m=N$.
\end{claim}

\begin{theorem}[Strict monotonicity]
    \label{thm:diagonal-monotonicity}
    For every $n\geq2$, $m_{n,1}<m_{n,2}<\cdots<m_{n,n}.$
\end{theorem}

\begin{proof}
    Let $1\leq i\leq n-1$ be an arbitrary index. Since $0<4i+1<2N$ and $0<4i+3<2N,$   both denominator angles in equation~\eqref{eq:adjacent-gap} lie in $(0,\pi)$. Therefore, both denominators are strictly positive, and both summands are nonnegative. By Claim~\ref{claim:vanishing-numerator}, a numerator can be $0$ only when $n$ is even and the corresponding odd integer, either $4i+1$ or $4i+3$, equals $N$. Since $4i+1$ and $4i+3$ differ by $2$, they cannot both equal $N$. Therefore, the two numerators cannot be $0$ simultaneously. As a result, at least one summand in equation \eqref{eq:adjacent-gap} is strictly positive, and therefore $m_{n,i+1}-m_{n,i}>0.$  Since $i$ was arbitrary, Theorem~\ref{thm:diagonal-monotonicity} follows.
\end{proof}

Our proof uses the fact that, for an invertible  real symmetric matrix $X$, the map $X\mapsto\Tr(|X|)$ is smooth, with  differential
\begin{align}
    D\bigl(\Tr|\cdot|\bigr)_X[H]
    =\Tr\bigl(\sgnmat(X)H\bigr), \quad \text{where} \quad \sgnmat(X):=X|X|^{-1}.
    \label{eq:nuclear-norm-differential}
\end{align}

\section{Proof of the main theorem}
\label{sec:general-proof}
Recall that we have  
\begin{align*}
  \Delta_g[i,i] = \frac{g(i)}{G_n}-\frac1n.
\end{align*}

\begin{lemma}\label{lem:general-smoothness}
    Under the premise in Theorem~\ref{thm:main} on $g$, the  function $f_g$ defined by equation \eqref{eq:def-fg} is continuously differentiable on an open neighborhood of $[0,1]$.
\end{lemma}

\begin{proof}
    The $i$-th diagonal entry of $P_g(\epsilon)$ is
    \begin{align}
        p_{g,i}(\epsilon) :=\frac{1-\epsilon}{n} +\epsilon\frac{g(i)}{G_n}.
        \label{eq:general-diagonal-entry}
    \end{align}
   
    Since both endpoints are strictly positive,  $p_{g,i}(\epsilon)>0$ for every $\epsilon\in[0,1]$. As there are only  finitely many indices, all entries remain positive on some open  neighborhood of $[0,1]$. Therefore,  $\epsilon\mapsto P_g(\epsilon)^{1/2}$ is a smooth map.  By Corollary~\ref{cor:absolute-value}, we have that $\Hcount[n] $ is invertible.  Therefore, $B_g(\epsilon)$ is invertible wherever $P_g(\epsilon)$ is positive  definite. This proves that $f_g$ is continuously differentiable.
\end{proof}

\begin{lemma}
    \label{lem:general-first-variation}
    For any $g:\N\to\R_{++}$, 
    \begin{align*}
        f_g'(0) &= \Tr\bigl(|\Hcount[n] |\Delta_g\bigr) = \sum_{i=1}^n \left(\frac{g(i)}{G_n}-\frac1n \right)m_{n,i} = \frac1{G_n} \left[\sum_{i=1}^n g(i)m_{n,i}-\frac1n\left(\sum_{i=1}^n g(i)\right)\left(\sum_{i=1}^n m_{n,i}\right)\right].
    \end{align*}
\end{lemma}

\begin{proof}
    Set $Q_g(\epsilon):=P_g(\epsilon)^{1/2}.$  Then $Q_g(0)=\frac{I_n}{\sqrt n}.$  Differentiating the square root of equation   \eqref{eq:general-diagonal-entry} and evaluating at $\epsilon=0$ gives
    \begin{align*}
        Q_g'(0) &=\diag\!\left(\frac{\sqrt n}{2}\left(\frac{g(i)}{G_n}-\frac1n\right)\right)_{i=1}^n =\frac{\sqrt n}{2}\Delta_g.
    \end{align*}
  
    Applying the product rule to $B_g$ (equation \eqref{eq:def-fg}), we have 
    \begin{align*}
        B_g'(0) &=Q_g'(0)\Hcount[n] Q_g(0) +Q_g(0)\Hcount[n] Q_g'(0) =\frac12 \left(\Delta_g\Hcount[n] +\Hcount[n] \Delta_g \right).
    \end{align*}
  
    By Lemma~\ref{lem:general-smoothness}, and  equation \eqref{eq:nuclear-norm-differential}
    \begin{align*}
        f_g'(0) &=\frac12\Tr\!\left(\sgnmat(\Hcount[n] )\left( \Delta_g\Hcount[n] +\Hcount[n] \Delta_g\right) \right) \\
        &=\frac12\Tr\!\left(\left(\Hcount[n] \sgnmat(\Hcount[n] ) + \sgnmat(\Hcount[n] )\Hcount[n]  \right) \Delta_g \right) = \Tr\bigl(|\Hcount[n] |\Delta_g\bigr).
    \end{align*}
   
    Since $\Delta_g$ is a diagonal matrix,  equation \eqref{eq:def-mni} and using the definition of $\Delta_g$ gives   the first equality in the lemma. Finally, using  $G_n=\sum_{i=1}^n g(i)$ and collecting terms gives  the second equality.
\end{proof}

The following proposition follows by using Lemma~\ref{lem:covariance-identity} with $a_i:=g(i) $ and $b_i:=m_{n,i}$.
\begin{proposition}
    \label{prop:general-pairwise}
    Under the positivity assumption,
    \begin{align*}
        f_g'(0) =\frac{1}{nG_n} \sum_{1\leq i<j\leq n} \bigl(g(j)-g(i)\bigr) \bigl(m_{n,j}-m_{n,i}\bigr).
    \end{align*}
\end{proposition}

\begin{proof}[Proof of Theorem~\ref{thm:main}]
    For every pair $1\leq i<j\leq n$, the monotonicity assumption on $g$ in  Theorem~\ref{thm:main} gives $g(j)-g(i)\geq 0.$  Theorem~\ref{thm:diagonal-monotonicity} gives $m_{n,j}-m_{n,i}>0.$  Since $g$ is not constant on $\{1,\ldots,n\}$, there are indices  $i<j$ for which $g(j)-g(i)>0$. For this pair, the product in  Proposition \ref{prop:general-pairwise} is strictly positive. It follows that $f_g'(0)>0.$  Set $c_{n,g}:=f_g'(0)>0.$ By Lemma~\ref{lem:general-smoothness}, $f_g'$ is continuous at $0$.  Therefore, there exists $\delta_{n,g}>0$ such that
    \begin{align*}
        |f_g'(t)-c_{n,g}|  <\frac12c_{n,g}
    \end{align*}
    whenever $0\leq t\leq\delta_{n,g}$. Define
    \begin{align*}
        \epsilon_{n,g} :=\min\left\{\frac12,\delta_{n,g}\right\}.
    \end{align*}
  
    Then $\epsilon_{n,g}\in(0,1)$ and
    \begin{align*}
        f_g'(t)>\frac12c_{n,g}>0
    \end{align*}
    for every $0\leq t\leq\epsilon_{n,g}$. Therefore, for every $0<\epsilon\leq\epsilon_{n,g}$,
    \begin{align*}
        f_g(\epsilon)-f_g(0) &=\int_0^\epsilon f_g'(t) dt >\int_0^\epsilon\frac12c_{n,g} dt =\frac12c_{n,g}\epsilon >0.
    \end{align*}
    This completes the proof of  Theorem~\ref{thm:main}.
\end{proof}

\medskip
\noindent 
{\bf Acknowledgment.} We thank Nikita Kalinin for telling us about the observation made by Amr Yehudayoff regarding the symmetrization of the counting matrix, and Zongrui Zou for painstakingly checking all the proofs. We also thank the organizers of the workshop on graph algorithms, celebrating the 60th birthday of Monika Henzinger, whose invitation prompted us to work on this problem. 

\bibliographystyle{plain}
\bibliography{privacy}

\end{document}